\documentclass[11pt,letterpaper]{article}
\usepackage[T1]{fontenc}
\usepackage{lmodern,amsmath,amssymb,amsthm,booktabs,microtype}
\usepackage[margin=1in]{geometry}
\usepackage[ruled,vlined,linesnumbered]{algorithm2e}
\usepackage[hidelinks]{hyperref}

\newcommand{\E}[1]{\mathbb{E}\!\left[#1\right]}

\newcommand{\ALG}{\mathrm{ALG}}
\newcommand{\OPT}{\mathrm{OPT}}

\newcommand{\Mopt}{M^*}

\newtheorem{theorem}{Theorem}[section]
\newtheorem{lemma}[theorem]{Lemma}
\newtheorem{proposition}[theorem]{Proposition}
\newtheorem{corollary}[theorem]{Corollary}

\newtheoremstyle{italicremark}
  {.5\topsep}{.5\topsep}{\itshape}{}{\itshape}{.}{ }{}
\theoremstyle{italicremark}
\newtheorem{remark}[theorem]{Remark}
\newtheorem*{remark*}{Remark}

\SetKwProg{Fn}{Function}{}{}
\DontPrintSemicolon

\title{Optimal Single-Sample Prophet Inequalities for Matching with Vertex Arrivals and Combinatorial Auctions with XOS Valuations}

\author{
    Haim {Kaplan}\thanks{The Blavatnik School of Computer Science and AI, Tel Aviv University, Tel Aviv, Israel.
    Emails: \texttt{\{haimk, dnaori\}@tau.ac.il}. This research was supported by ISF grant number 1156/23 and the Blavatnik Research Foundation.} 
    \and
    David {Naori}\footnotemark[1]
}

\date{}

\begin{document}
\maketitle

\begin{abstract}
We show that a single independent sample from each distribution
suffices to achieve a competitive ratio of $1/2$ for edge-weighted
matching with vertex arrivals and for combinatorial auctions with
XOS valuations. This is the best possible competitive ratio even
with full knowledge of the distributions. Our guarantees hold
against a realization-oblivious adversary that chooses the arrival order
before any draws are made from the underlying distributions.

We develop a simple algorithmic approach for bipartite matching
with one-sided vertex arrivals and extend it in two directions.
First, we show that the same algorithm applies to general graphs,
where the weight of each edge is revealed when its second endpoint
arrives. Second, we adapt our approach to combinatorial auctions
with XOS valuations.
\end{abstract}

\section{Introduction}\label{sec:introduction}

In the \emph{online edge-weighted matching problem} with \emph{one-sided
vertex arrivals}, we are given a bipartite graph $G=(L,R,E)$. The
vertices in $R$ are available from the start, and those in $L$ arrive
one at a time in adversarial order. When a vertex arrives, the weights
of its incident edges are revealed, and the algorithm must immediately
and irrevocably decide whether to match it to an unmatched neighbor or
leave it unmatched. The goal is to maximize the total weight of the
matching.

In the more general setting of \emph{combinatorial auctions}, the
vertices in $L$ represent buyers and those in $R$ represent items.
A buyer may now receive a set of items, called a \emph{bundle}.
Each buyer has a valuation that assigns a value to every bundle.
When a buyer arrives, the algorithm learns the buyer's valuation
and must immediately decide which of the remaining items to allocate
to that buyer. The goal is to maximize the \emph{social welfare},
namely the sum of the buyers' values for the bundles they receive.

In the \emph{prophet setting}, an adversary chooses a distribution
$D_v$ for each $v\in L$. In matching, the weights of the edges
incident to $v$ are drawn jointly from $D_v$. In a
combinatorial auction, buyer $v$'s valuation is drawn from $D_v$.
These draws are independent across vertices in $L$. The adversary is
called \emph{realization-oblivious} if it chooses the arrival order
before any draws are made. The algorithm knows the distributions in advance
and competes against a \emph{prophet} who knows all the realized
weights or valuations and computes an optimal solution.

In the classical \emph{single-choice problem} ($|R|=1$), an online
algorithm can obtain at least half the prophet's expected
reward~\cite{krengel1977semiamarts}. This competitive ratio of $1/2$
is best possible. Against a realization-oblivious adversary, the same $1/2$
guarantee was established in~\cite{feldman2015posted,ezra2022general}
for bipartite matching with one-sided vertex arrivals and, more
generally, for combinatorial auctions with \emph{XOS} valuations.
A valuation is XOS if it is the maximum of finitely many additive
valuations, where an additive valuation assigns to each bundle the
sum of the values of its items. XOS is the most general class in
the standard hierarchy of valuations~\cite{feldman2015posted} for
which the $1/2$ guarantee is attainable. Indeed, Cristi and
Zhang~\cite{cristi2026subadditive} recently showed that no online
algorithm can achieve a competitive ratio of $1/2$ for the larger
class of subadditive valuations.

A natural question is whether we can still achieve the optimal
$1/2$ guarantee if we replace full knowledge of the distributions
with a single sample from each. In the
\emph{single-sample setting}, the algorithm does not know the
distributions but receives one independent sample from each $D_v$
in advance. For the single-choice problem, Rubinstein, Wang, and
Weinberg~\cite{rubinstein2020optimal} showed that a single sample
suffices to obtain this guarantee. More recently, the same was shown
for general matroids against a realization-oblivious
adversary~\cite{abdi2026rank}.

For matching and combinatorial auctions, however, the known
single-sample guarantees were still well below
$1/2$~\cite{caramanis2022single,kaplan2022online,duetting2024allocations,chawla2026reduction}.
The best known competitive ratio for bipartite matching with one-sided
vertex arrivals was approximately $1/5.83$, obtained in our earlier
work with Raz~\cite{kaplan2022online}. For combinatorial auctions
with XOS valuations, it was approximately $1/10.39$, obtained by
Chawla and Dang~\cite{chawla2026reduction}.

\subsection{Our results}

We close this gap. We achieve the optimal competitive ratio of $1/2$
against a realization-oblivious adversary, using only a single sample
from each distribution.

We design an algorithm for bipartite matching with one-sided vertex
arrivals (Section~\ref{sec:one-sided}) and extend this result in two
distinct directions. First, we show that for vertex arrivals in
general graphs, the same algorithm matches the optimal $1/2$
guarantee obtained by Ezra, Feldman, Gravin, and
Tang~\cite{ezra2022general} with known distributions
(Section~\ref{sec:general-arrivals}). In this setting, all vertices
arrive online and the weight of each edge is revealed when its second
endpoint arrives. Second, we adapt our approach to obtain the same
guarantee for combinatorial auctions with XOS valuations
(Section~\ref{sec:xos}).

In fact, we prove a stronger result. All our guarantees hold in the
\emph{two-faced model} introduced in~\cite{kaplan2022online}. This
model differs from the single-sample setting only in how the samples
and the input revealed online are generated. Instead of choosing
a distribution $D_v$ for each arriving vertex or buyer $v$, the
adversary specifies two possible outcomes, called the \emph{faces}
of $v$. Independently for each $v$, a fair coin determines which
face serves as the sample and which is revealed online.
Any algorithm that achieves a given competitive ratio in the two-faced
model also achieves it in the single-sample setting.

For both matching problems, our algorithm provides the stronger
guarantee of \emph{$1/2$-probability-competitiveness}. This means
that for every edge $e$ and each of its possible weights $w$, the
probability that our algorithm accepts $e$ at weight $w$ is exactly
half the probability that the maximum-weight matching for the
weights revealed online includes $e$ at that weight.\footnote{  If there are several maximum-weight matchings, the guarantee holds against the one specified by our algorithm’s tie-breaking rule. }

For combinatorial auctions with XOS valuations, our algorithm
achieves the $1/2$ guarantee even against the optimum of the
standard configuration LP for the valuations revealed online.

All three results rely on a simple and, in hindsight, natural way
of combining the samples with the information revealed online.
We believe that this approach will be useful in deriving single-sample
prophet inequalities for other problems as well.

\subsection{Technical overview}\label{sec:technical-overview}

We illustrate our approach for bipartite matching with one-sided
vertex arrivals. With known distributions, a common technique in
prophet inequalities is to simulate an offline algorithm using fresh
samples~\cite{ezra2022general,correa2023constant,macrury2026efficient}.
For example, when a left vertex $v_i$ arrives in round $i$, an online
algorithm can compute a maximum-weight matching on the entire graph
using the \emph{online weights} revealed at $v_i$ and fresh samples
for all other left vertices. If this matching pairs $v_i$ with $r$,
we call $(v_i,r)$ the \emph{candidate edge}.

Since the samples have the same joint distribution as the online
weights they replace, $(v_i,r)$ is as likely to be the candidate
edge at weight $w$ as it is to belong to the offline optimum at
that weight. To obtain a competitive ratio of $1/2$, it therefore
suffices to design an \emph{acceptance rule} that accepts $(v_i,r)$
with probability $1/2$ conditioned on its being the candidate edge
at weight $w$.

Since we can accept $(v_i,r)$ only if $r$ is free, we need $r$ to
be free with probability at least $1/2$ under the same conditioning.
With fresh samples in each round, the current candidate edge and
its weight are independent of all earlier decisions. We can
therefore drop this conditioning and analyze each earlier round
separately to bound the probability that $r$ is already occupied.

With only a single sample per vertex, we can reuse the samples and
still obtain the same candidate probabilities in each round. This,
however, introduces dependencies across rounds. In particular, a
sample used to determine whether $(v_i,r)$ is the candidate edge
may also have influenced whether the algorithm matched $r$ in an
earlier round. Thus, conditioning on $(v_i,r)$ being the candidate
edge may affect the probability that $r$ is free.

\paragraph{Our approach.}
We address these dependencies through two choices in the design
of our algorithm. Both are guided by the information available in
the two-faced model just before $v_i$ arrives. At this point, the
algorithm has seen both faces of each earlier vertex, but only
the samples of $v_i$ and all later vertices (the \emph{sample suffix}).

First, to compute the candidate edge in round $i$, we use the
online weights of $v_i$ and the samples of all later vertices.
For each earlier vertex, we toss a fresh independent fair coin
to choose between its two faces, effectively \emph{replacing}
the model's coin with our own. 
Since these choices are independent across vertices, the weights
we use have the same joint distribution as the online weights,
just as with fresh samples.

Second, when defining our acceptance rule, we condition on the
candidate edge \emph{and on the sample suffix}. Suppose that
$(v_i,r)$ is the candidate edge in round $i$. Let $p$ be the
probability that $r$ is free before round $i$ under this
conditioning. If $r$ is free, we accept $(v_i,r)$ with probability
$1/(2p)$. Thus, under the above conditioning, the algorithm
accepts $(v_i,r)$ with probability $p\cdot\frac{1}{2p}=1/2$,
provided that $p\ge 1/2$.
One reason we condition on the sample suffix is to allow the
algorithm to implement this acceptance rule using only the
information available to it in round $i$. We return to this point
at the end of the overview.

\paragraph{The analysis.}
It remains to show that $p\ge 1/2$. The key to our analysis is how
the randomness of the algorithm and the randomness of the model
combine once we condition on the sample suffix.
Under this conditioning, we obtain two useful properties.
First, the candidate edge in round $i$ is \emph{independent} of all
earlier decisions. Second, the matchings used to compute the candidate
edges in all earlier rounds have the \emph{same distribution}.

\emph{Independence of the candidate edge.}
The candidate edge in round $i$ is determined by the maximum-weight
matching computed in that round, which in turn is determined by the
face used for each online vertex. Conditioning on the sample suffix
fixes the faces used for $v_i$ and all later vertices (the algorithm
uses the online weights of $v_i$, which are determined by its sample).
For each earlier vertex, the algorithm chooses between its two faces using
a fresh coin in round $i$. These coins are independent of the entire
history of earlier rounds, and hence so is the candidate edge.

To see how we use this independence, recall that $p$ is the
probability that $r$ is free before round $i$, conditioned on both
the sample suffix and $(v_i,r)$ being the candidate edge. By
independence, we can drop the latter conditioning. Thus, just as
with fresh samples, we can now analyze each earlier round separately
to bound $1-p$, the probability that $r$ is already occupied
conditioned only on the sample suffix.

\emph{The common distribution of the earlier matchings.}
We first show how to use the second property to prove that $1-p\le 1/2$,
which gives the desired bound $p\ge 1/2$. We then discuss why this
property holds.

We prove $1-p\le 1/2$ by induction on $i$. By the induction hypothesis
and our acceptance rule, for each $j<i$, the probability that the
algorithm matched
$v_j$ to $r$ is half the probability that $(v_j,r)$ was the candidate
edge in round $j$.

Let $M_j$ be the maximum-weight matching computed by the algorithm
in round $j$. Since $(v_j,r)$ was the candidate edge precisely when
it belonged to $M_j$, and the algorithm can match $r$ at most once,
we have
\begin{equation}\label{eq:overview-occupancy}
  1-p = \frac{1}{2}\sum_{j<i}\Pr[(v_j,r)\in M_j].
\end{equation}

It remains to show that the sum is at most $1$. This is where we
use the fact that $M_1,\ldots,M_{i-1}$ have the \emph{same distribution}.
Indeed, consider a single \emph{auxiliary matching} $M^{\mathrm{aux}}$
drawn from this distribution. Replacing $M_j$ by $M^{\mathrm{aux}}$
in each term leaves the sum unchanged. The sum is then simply the
probability that $M^{\mathrm{aux}}$ matches $r$ to some earlier
vertex $v_j$, and is therefore at most $1$. Hence $1-p\le 1/2$,
completing the induction.

We now show why $M_1,\ldots,M_{i-1}$ have the same
distribution. To this end, consider the randomness that determines
$M_j$. For $v_i$ and all later vertices, the algorithm used their
samples, which are fixed by our conditioning. For each of the
first $i-1$ vertices, the algorithm is equally likely to use either
face, and only the source of randomness changes with $j$:
The algorithm's fresh coins determined the faces of
$v_1,\ldots,v_{j-1}$, while the model's coins determined the online
weights of $v_j$ and the samples of $v_{j+1},\ldots,v_{i-1}$.
Under our conditioning, all these coins are independent
and fair. Thus, the distribution of $M_j$ is the same for every
$j<i$.

\emph{Implementing the acceptance rule.}
Our choice of conditioning also allows the algorithm to generate
the acceptance coin with heads probability $1/(2p)$ using only
the information available to it in round $i$. Recall that $1-p$
is half the probability that $M^{\mathrm{aux}}$ matches $r$ to
an earlier vertex (by~\eqref{eq:overview-occupancy} and the
argument that follows it). The algorithm can draw $M^{\mathrm{aux}}$
using the observed sample suffix and choosing uniformly between
the two known faces of each earlier vertex. We show how to generate
this coin without computing $p$ explicitly, using at most one such
draw in expectation.

\subsection{Further related work}\label{sec:related-work}

Azar, Kleinberg, and Weinberg~\cite{azar2014limited} introduced
single-sample prophet inequalities, which have since been studied
extensively~\cite{rubinstein2020optimal,caramanis2022single,kaplan2022online,duetting2024allocations,pashkovich2025rank,nuti2026static,abdi2026rank,chawla2026reduction,rubinstein2026improved,chawla2026subadditive}.
They gave a reduction that turns any \emph{order-oblivious} algorithm
in the random-order model into an algorithm for the single-sample
setting with the same competitive ratio. An order-oblivious algorithm
observes a prefix of the randomly ordered sequence without accepting
any elements, and its guarantee holds for any order of the remaining
elements.

In our earlier work with Raz~\cite{kaplan2022online}, we introduced
the two-faced model after observing that several known single-sample
algorithms retain their guarantees in this stronger setting.\footnote{A
similar model was studied in~\cite{caramanis2022single} under the
name of \emph{pointwise single-sample prophet inequalities}.
The authors of~\cite{duetting2024allocations} refer to a variant
with a known arrival order as the \emph{Game of Googol} with one
sample. The name refers to the \emph{two-sided Game of Googol}
introduced by Correa, Cristi, Epstein, and Soto~\cite{correa2020googol},
a random-order variant of the two-faced model for the single-choice
problem.}
We showed that the reduction of~\cite{azar2014limited} extends
to this model even when elements arrive in batches.

For bipartite matching with one-sided vertex arrivals, we gave a
tight order-oblivious analysis of the greedy-based algorithm of
Korula and P{\'a}l~\cite{korula2009secretary}. Applying our reduction,
we obtained a competitive ratio of approximately $1/5.83$ in the
two-faced model. In concurrent and independent work, the authors
of~\cite{caramanis2022single} developed a general framework for
analyzing greedy algorithms directly in the single-sample setting.
For the same matching problem, but with independent edge weights,
they obtained a competitive ratio of $1/8$.\footnote{Note that the
matching guarantees of~\cite{kaplan2022online,caramanis2022single}
hold against a \emph{realization-aware adversary}, who may choose
the arrival order after seeing all the sample and online weights.
In contrast, the $1/2$ guarantees for known
distributions~\cite{feldman2015posted,ezra2022general} were
established against a \emph{realization-oblivious adversary}.}

In~\cite[Theorem~4.2]{kaplan2022online}, we claimed a $2/5$ upper
bound on the competitive ratio against a
realization-aware adversary in the two-faced model.
The construction, however, uses a realization-oblivious adversary,
so our $1/2$ guarantee applies to all the instances in that proof.
We have since found a gap in the argument, which we explain in
Appendix~\ref{sec:adverse}.

For combinatorial auctions, the authors of~\cite{caramanis2022single}
obtained a competitive ratio of $1/24$ for \emph{budget-additive}
valuations, i.e., additive valuations capped at a budget. They
assumed that the budgets are known in advance and the item values
are drawn independently. For general XOS valuations,
the authors of~\cite{duetting2024allocations} obtained
the first constant single-sample guarantee, achieving a competitive
ratio of $1/576$. Chawla and Dang~\cite{chawla2026reduction}
subsequently improved this ratio to approximately $1/10.39$.

With $O(\log\log |R|)$ samples per buyer, Rubinstein and
Singla~\cite{rubinstein2026improved} gave a truthful mechanism
for XOS valuations that achieves a competitive ratio of
$1/(2+\varepsilon)$ for any fixed $\varepsilon>0$, assuming
the arrival order is known in advance.

For the more general class of subadditive valuations, the authors
of~\cite{macrury2026efficient} gave an efficient
$1/(6+\varepsilon)$-competitive algorithm with sampling access
to the distributions. In each round,
their algorithm solves a configuration LP using the arriving buyer's
valuation and fresh samples for all other buyers. It then draws a
candidate bundle for the arriving buyer from the LP solution.
Their analysis uses the independence of the candidate bundles across
buyers to bound the loss in welfare due to conflicts over items.
In our algorithm for XOS valuations, we follow a similar approach
to choosing candidate bundles. With only one sample per buyer,
we reuse the samples across rounds, along with the online valuations
of earlier buyers. To handle the resulting dependencies, we extend
the technique we used for matching.

With a single sample per buyer, Chawla and Dang~\cite{chawla2026subadditive} recently achieved a competitive ratio of $1/120$ for subadditive valuations,
the first constant guarantee in this setting.

\section{Bipartite graphs with one-sided vertex arrivals}\label{sec:one-sided}

Let $G=(L,R,E)$ be a bipartite graph. The vertices in $R$ are available
from the start, and the vertices in $L$ arrive online, one at a time. Before
the first arrival, the algorithm receives $G$ and a sample weight for
each edge. When a left vertex arrives, it reveals the online weights
of its incident edges. The algorithm must immediately match it to an
unmatched right neighbor or leave it unmatched. The goal is to maximize
the total online weight of the edges it accepts.

\subsection{The two-faced model with a realization-oblivious adversary}\label{sec:model}

\begin{enumerate}
\item \emph{Instance.}
The adversary fixes the graph $G$ and an arrival order
$v_1,\ldots,v_n$ of the left vertices. For each $v_i$, it fixes two
weight vectors $a_i,b_i\in\mathbb{R}_{\ge 0}^{R}$, called the two
\emph{faces} of $v_i$. For each neighbor $r\in R$, the entries
$a_i(r)$ and $b_i(r)$ give the two possible weights of the edge
$(v_i,r)$. For every $r$ with $(v_i,r)\notin E$, both entries are zero.

\item \emph{Sample and online weights.}
For each left vertex, one of its two weight vectors is chosen
uniformly at random as its sample. The other is revealed when
that vertex arrives online. More concretely, let $S_i$ and $W_i$
denote the sample and online vectors of $v_i$, respectively.
For each $v_i$, toss an independent fair coin, which we call its
\emph{face coin}. On heads, set $(S_i,W_i)=(a_i,b_i)$. On tails,
set $(S_i,W_i)=(b_i,a_i)$. Write $S$ and $W$ for the collections
of sample and online vectors, respectively. Before the first
arrival, the algorithm receives the sample vector of each left
vertex. The arrival order is not revealed in advance.

\item \emph{Online arrivals.}
In round $i$, the algorithm receives $v_i$ together with its online
weight vector $W_i$. For each edge $e=(v_i,r)\in E$, write $W_e=W_i(r)$
for its online weight. The algorithm must immediately decide whether to
match $v_i$ to a \emph{free} (unmatched) neighbor or leave it unmatched.
This decision is irrevocable. If it accepts the edge $e=(v_i,r)$, it
earns $W_e$ and both endpoints become \emph{occupied}.
\end{enumerate}

The adversary fixes the arrival order before the coin tosses that
determine the sample and online weights. We call such an adversary
a \emph{realization-oblivious adversary}.\footnote{Such an adversary
is called an \emph{oblivious adversary} in~\cite{ezra2022general}.}

\begin{remark*}
In~\cite{kaplan2022online}, we considered a stronger adversary
that chooses the arrival order after seeing all the sample and online
weight vectors. We call such an adversary a \emph{realization-aware
adversary}. We consider this adversary in Appendix~\ref{sec:adverse}.
Throughout the main text, we assume that the adversary is
realization-oblivious.
\end{remark*}

\paragraph{Competitive ratio and probability competitiveness.}
Consider any online algorithm for this problem. Let $M$ be the matching
it returns and let $\ALG=\sum_{e\in M}W_e$ be its online weight.
Throughout the paper, we treat the maximum-weight matching as unique
for every assignment of weights to the edges of $G$. To this end,
we use the same tie-breaking rule whenever we compute or refer to a
maximum-weight matching.\footnote{We assign each vertex of $G$ a
distinct label that remains fixed throughout. We always present the
input to the same deterministic algorithm in the order induced by
these labels, so that we obtain the same matching for the same
assignment of edge weights.}
We call the maximum-weight matching for the
online weights $W$ the \emph{offline optimum} and denote it by
$\Mopt(W)$. Its weight is
$\OPT(W)=\sum_{e\in\Mopt(W)}W_e$.

An algorithm is \emph{$c$-competitive} in the two-faced model with a
realization-oblivious adversary if $\E{\ALG}\ge c\,\E{\OPT(W)}$ for every graph,
every arrival order, and every choice of weight vectors.
Both expectations are over the coin tosses
that determine the sample and online weights. $\E{\ALG}$ is also over
the algorithm's private randomness.

We also consider the stronger notion of \emph{probability competitiveness}.
For each edge $e=(v_i,r)\in E$ and each possible weight
$w\in\{a_i(r),b_i(r)\}$, let $P_{e,w}=\Pr[e\in\Mopt(W),\,W_e=w]$
be the probability that the offline optimum uses $e$ at weight $w$.
An algorithm is \emph{$c$-probability-competitive} if, for every instance and every
such pair $(e,w)$, it accepts $e$ at weight $w$ with probability at
least $cP_{e,w}$.

Every $c$-probability-competitive algorithm is $c$-competitive.
This is because, for each edge $e$ and each of its possible weights $w$,
we have $w\cdot\Pr[e\in M,\,W_e=w]\ge c\cdot w\cdot P_{e,w}$.
Summing over all such pairs $(e,w)$ gives
\[
  \E{\ALG}
    =\sum_{e\in E}\sum_w w\,\Pr[e\in M,\,W_e=w]
    \ge c\sum_{e\in E}\sum_w w\,P_{e,w}
    =c\,\E{\OPT(W)}.
\]

\paragraph{Relation to the single-sample prophet inequality.}
In the \emph{single-sample prophet model}, each left vertex $v\in L$ has
an unknown joint distribution $D_v$ over the weights of its incident
edges. Its sample vector and online vector are independent draws from
$D_v$, and the pairs of draws are independent across vertices. As in
the two-faced model, a realization-oblivious adversary fixes the arrival order
before the draws. Before the first online
arrival, the algorithm receives one sample vector for each left vertex.
When $v$ arrives, the algorithm receives its online vector and must
immediately match $v$ to a free neighbor or leave it unmatched.

An algorithm is \emph{$c$-competitive}
if it guarantees $\E{\ALG}\ge c\,\E{\OPT(W)}$ for every graph, every
choice of vertex distributions, and every arrival order.
Both expectations are over the sample and online draws, and $\E{\ALG}$
is also over the algorithm's private randomness.

To define probability competitiveness in this model, we consider
intervals of weights, since the event $W_e=w$ may have probability $0$
for every $w$. An algorithm is \emph{$c$-probability-competitive} if,
for every instance, every edge $e$, and every interval
$I\subseteq\mathbb{R}_{\ge 0}$, we have
$\Pr[e\in M,\,W_e\in I]\ge c\cdot\Pr[e\in\Mopt(W),\,W_e\in I]$.

In~\cite{kaplan2022online}, we showed that,
against a realization-aware adversary, every $c$-competitive algorithm
in the two-faced model is also $c$-competitive in the single-sample
prophet model. The same argument applies to a realization-oblivious adversary
and extends to probability competitiveness.

\begin{corollary}[Transfer for a realization-oblivious adversary]\label{cor:oblivious-transfer}
Against a realization-oblivious adversary, every $c$-competitive algorithm
in the two-faced model is $c$-competitive in the single-sample prophet model.
The same holds for $c$-probability-competitiveness.
\end{corollary}
\begin{proof}
To apply the two-faced guarantee in the single-sample model, we draw
the sample and online weights in two stages. First, for each left vertex
$v$, draw two independent weight vectors from $D_v$, independently
across vertices. Let $F$ denote the collection of these pairs.
Second, toss an independent fair coin for each $v$ to
choose one vector as its sample and the other as its online vector.
This gives the single-sample distribution because, in either order,
the two vectors at $v$ are independent draws from $D_v$, and the pairs
are independent across vertices. Now condition on $F$. This
fixes the two faces of each vertex, and the
realization-oblivious adversary has already fixed the arrival order. The second
stage assigns the faces exactly as in this two-faced instance.

If the algorithm is $c$-competitive in the two-faced model, then
$\E{\ALG\mid F}\ge c\,\E{\OPT(W)\mid F}$.
Taking expectations over $F$ gives $\E{\ALG}\ge c\,\E{\OPT(W)}$.

If the algorithm is $c$-probability-competitive in the two-faced model,
then for every edge $e$ and each of its possible weights $w$, we have
$\Pr[e\in M,\,W_e=w\mid F]\ge
c\cdot\Pr[e\in\Mopt(W),\,W_e=w\mid F]$. Summing this inequality over the
possible weights of $e$ that belong to $I$ and taking expectations
over $F$ gives $\Pr[e\in M,\,W_e\in I]\ge c\cdot\Pr[e\in\Mopt(W),\,W_e\in I]$.
\end{proof}

We therefore state the remaining guarantees for a realization-oblivious
adversary in the two-faced model.

\subsection{The matching algorithm}\label{sec:fixed}

We now describe our algorithm for bipartite graphs with one-sided vertex
arrivals in the two-faced model with a realization-oblivious adversary. When $v_i$
arrives, the algorithm computes the maximum-weight matching on the entire
graph $G$, using the online vector $W_i$ for $v_i$ and one weight vector
for each other left vertex, chosen as described below.
If this matching pairs $v_i$ with $r$, we call $e_i=(v_i,r)$ the
\emph{candidate edge}. It is the only edge the algorithm may accept
in round $i$. If the matching leaves $v_i$ unmatched, there is no
candidate edge and the round ends. The algorithm also skips the round
if the candidate's right endpoint is already occupied in the online
matching. If the endpoint is free, the algorithm accepts $e_i$ with
a probability that we define below.

A common technique in prophet inequalities is to compute an offline
optimum in each round using the values revealed in
that round and samples for all other arrivals.
In particular, the matching algorithm
in~\cite{ezra2022general} uses a fresh sample of the weight vector of
every other left vertex in each round. This makes the candidate edges
independent across rounds but requires $\Omega(n)$ samples from each
distribution. With only one sample per vertex, we can still generate
a candidate edge with the same distribution for each arriving vertex
by reusing the samples across rounds. This, however, introduces
dependencies between candidate edges, and accounting for these
dependencies is the main challenge we address.

\paragraph{Choosing the weight vectors in round $i$.}
For each earlier vertex $v_j$ ($j<i$), both $S_j$ and $W_j$ are available.
The algorithm chooses between them with equal probability, using a
fresh independent coin for each earlier vertex in each round. For the
arriving vertex $v_i$, it uses the online vector $W_i$. For each later
vertex $v_j$ ($j>i$), it uses the sample vector $S_j$, the only
vector available for that vertex.

\paragraph{Accepting the candidate edge.}
Fix an edge $e=(v_i,r)$ and a possible weight $w$. We show in
Lemma~\ref{lem:candidate} that $e$ is the candidate at weight $w$
with probability $P_{e,w}$,
the same probability that the offline optimum uses $e$ at weight $w$.
Thus, to obtain $1/2$-probability-competitiveness, it suffices to
accept $e$ with probability $1/2$ conditioned on
its being the candidate at weight $w$.
In fact, we design our acceptance rule so that the
algorithm accepts $e$ with probability $1/2$ even after further
conditioning on the sample vectors of the current and later
vertices. Note that on a fixed two-faced instance,
$S_i$ determines $W_i$ and hence the online weight of $e$.

Suppose the candidate edge in round $i$ is $e_i=(v_i,r)$. Write
$S_{\ge i}=(S_i,\ldots,S_n)$ for the sample vectors of the current
and later vertices, and $s_{\ge i}$ for their observed values. We define
the \emph{conditional occupancy probability} of $r$ before round $i$ by
\begin{equation}\label{eq:occupancy-definition}
  P_r=\Pr\!\left[r\text{ is occupied before round }i
     \,\middle|\, S_{\ge i}=s_{\ge i},\ e_i=(v_i,r)\right].
\end{equation}
That is, $P_r$ is the probability that the algorithm matched $r$ in
an earlier round, conditioned on the observed samples $s_{\ge i}$ and
on the candidate being $e_i=(v_i,r)$.
The probability is over the face coins of the
earlier vertices $v_1,\ldots,v_{i-1}$, the algorithm's coin tosses
in all earlier rounds, and the fresh coin tosses it uses to choose
the weight vectors in round $i$.

If $r$ is occupied, the algorithm skips the round. If $r$ is free,
it accepts $e_i$ with probability $\frac{1}{2}\cdot\frac{1}{1-P_r}$.
Conditioned on $S_{\ge i}=s_{\ge i}$ and $e_i=(v_i,r)$, $r$ is free
with probability $1-P_r$, so the algorithm accepts $e_i$ with
probability $1/2$. Similar adjustments to the acceptance probability
appear in~\cite{ezra2022general,papadimitriou2024beyond}.
Algorithm~\ref{alg:fixed} gives the full pseudocode.

\begin{algorithm}[H]
\caption{One-sided vertex arrivals with one sample}\label{alg:fixed}
\KwIn{The graph $G$ and the sample weight vector $S_j$ of each left vertex $v_j$}
$M\gets\varnothing$\;
\ForEach{arriving left vertex $v_i$ with online weight vector $W_i$}{
  Form $x=(x_1,\ldots,x_n)$ by choosing one weight vector per left vertex\;
  \Indp
  For each $j<i$, set $x_j$ to $S_j$ or $W_j$ using a fresh independent fair coin\;
  Set $x_i\gets W_i$\;
  For each $j>i$, set $x_j\gets S_j$\;
  \Indm
  Compute the maximum-weight matching $M_i\gets\Mopt(x)$ on $G$\;
  \lIf{$M_i$ leaves $v_i$ unmatched}{continue to the next round}
  Let the \emph{candidate edge} $e_i=(v_i,r)$ be the edge of $M_i$ incident to $v_i$\;
  \If{$r$ is free in $M$}{
    With $P_r$ given by~\eqref{eq:occupancy-definition}, add $e_i$ to $M$ with probability $\displaystyle\frac{1}{2}\cdot\frac{1}{1-P_r}$\;
  }
}
\Return{$M$}\;
\end{algorithm}

For the acceptance probability $\frac{1}{2}\cdot\frac{1}{1-P_r}$ to be
at most $1$, we need $P_r\le 1/2$ whenever the algorithm uses it.

\begin{lemma}[Occupancy bound]\label{lem:invariant}
Fix a round $i$ and a possible value $s_{\ge i}$ of $S_{\ge i}$.
For every possible candidate edge $(v_i,r)$ given these samples,
$P_r\le 1/2$.
\end{lemma}

We prove Lemma~\ref{lem:invariant} after the competitive analysis.
Its proof will also be useful in establishing the following proposition.

\begin{proposition}[Implementing the acceptance coin]\label{prop:implementation}
Given a candidate edge $(v_i,r)$ with $r$ free, the algorithm can
generate a coin flip with heads probability $\frac{1}{2}\cdot\frac{1}{1-P_r}$
using at most one additional maximum-weight matching computation in
expectation.
\end{proposition}

We now show that Algorithm~\ref{alg:fixed} is $1/2$-probability-competitive
in the two-faced model with a realization-oblivious adversary.

\begin{theorem}[Probability competitiveness]\label{thm:one-sided}
For every edge $e$ and each of its possible weights $w$,
Algorithm~\ref{alg:fixed} accepts $e$ at weight $w$ with probability
$P_{e,w}/2$.
\end{theorem}

Fix an instance, an edge $e=(v_i,r)$, and a possible weight $w$ of $e$.
To prove Theorem~\ref{thm:one-sided}, we first show that $e$ is the
candidate in round $i$ at weight $w$ with the same probability that
the offline optimum uses $e$ at that weight. We then use the
occupancy bound from Lemma~\ref{lem:invariant} to compute the
probability that the algorithm accepts $e$ given that it is the
candidate at weight $w$.

\begin{lemma}[Candidate edge probability]\label{lem:candidate}
$\Pr[e_i=e,\,W_e=w]=P_{e,w}$.
\end{lemma}
\begin{proof}
The algorithm uses the online weights $W_i$ of $v_i$ when it computes
its round-$i$ matching $M_i$. Thus $e_i=e$ and $W_e=w$ exactly when
$M_i$ contains $e=(v_i,r)$ at weight $w$.

For each $j<i$, the algorithm chooses between $S_j$ and $W_j$ by a
fresh fair coin, so it chooses either face of $v_j$ with equal
probability. For $v_i$ it uses the online face $W_i$, and for each
$j>i$ it uses the sample face $S_j$. Each of these is uniform over the
two faces of its vertex by the model's fair coin toss. The choices are
independent across vertices, so the weights used to compute $M_i$ have
the same distribution as the online weights $W$ used to compute
$\Mopt(W)$.
Thus, we have $\Pr[e_i=e,\,W_e=w]=\Pr[e\in\Mopt(W),\,W_e=w]=P_{e,w}$.
\end{proof}

\begin{lemma}[Acceptance of a candidate edge]\label{lem:acceptance}
If $e$ can be a candidate edge at weight $w$, then
$\Pr[e\in M\mid e_i=e,\,W_e=w]=1/2$.
\end{lemma}
\begin{proof}
Consider any value $s_{\ge i}$ that $S_{\ge i}$ can take given $e_i=e$
and $W_e=w$. Given $e_i=e$ and $S_{\ge i}=s_{\ge i}$, the probability
that $r$ is free before round $i$ is $1-P_r$ by~\eqref{eq:occupancy-definition}.
When $r$ is free, the algorithm accepts $e$ with probability
$\frac{1}{2}\cdot\frac{1}{1-P_r}$, which is at most one by
Lemma~\ref{lem:invariant}. Thus
\begin{align*}
  \Pr[e\in M\mid e_i=e,\,W_e=w,\,S_{\ge i}=s_{\ge i}]
    &= \Pr[e\in M\mid e_i=e,\,S_{\ge i}=s_{\ge i}]\\
    &= (1-P_r)\cdot\frac{1}{2}\cdot\frac{1}{1-P_r} = \frac{1}{2},
\end{align*}
where the first equality holds because the sample $s_i$ determines
the online vector $W_i$ and, by our choice of $s_{\geq i}$, fixes $W_e$ at $w$.
Taking the expectation over $S_{\ge i}$ gives the
claim.\qedhere
\end{proof}

\begin{proof}[Proof of Theorem~\ref{thm:one-sided}]
If $P_{e,w}=0$, Lemma~\ref{lem:candidate} implies that $e$ is never
the candidate at weight $w$ and hence is never accepted at that weight.
We may therefore assume $P_{e,w}>0$. Since the algorithm accepts only
candidate edges, Lemmas~\ref{lem:candidate} and~\ref{lem:acceptance} give
\begin{align*}
  \Pr[e\in M,\,W_e=w]
    &= \Pr[e_i=e,\,W_e=w]\cdot\Pr[e\in M\mid e_i=e,\,W_e=w]
     = P_{e,w}\cdot\frac{1}{2}. \qedhere
\end{align*}
\end{proof}

\begin{corollary}\label{cor:one-sided-weight}
Algorithm~\ref{alg:fixed} is $1/2$-competitive in the two-faced model
with a realization-oblivious adversary.
\end{corollary}
\begin{proof}
Multiplying the equality in Theorem~\ref{thm:one-sided} by $w$ and
summing over all edges $e$ and all distinct weights $w$ of each edge
gives $\E{\ALG}=\frac{1}{2}\E{\OPT(W)}$.
\end{proof}

\paragraph{Occupancy bound.}
\begin{proof}[Proof of Lemma~\ref{lem:invariant}]
We prove $P_r\le 1/2$ by induction on the round $i$. For the base case
$i=1$, every right vertex is free before the first arrival, so $P_r=0$.
Now fix $i>1$ and assume the lemma holds in every earlier round. Fix a
possible value $s_{\ge i}$ of $S_{\ge i}$ and a right vertex $r$ such
that $(v_i,r)$ can be the candidate given $S_{\ge i}=s_{\ge i}$.
We will use the induction hypothesis to express the probability that
the algorithm accepts each earlier edge $(v_j,r)$ in terms of the
probability that it is the candidate in round $j$. We will then show
that we can compute all these candidate probabilities using a single
auxiliary matching.

To express $P_r$ in terms of these earlier acceptance probabilities, we
first remove the conditioning on the current candidate from its
definition in~\eqref{eq:occupancy-definition}. To this end, we show
that, conditioned on $S_{\ge i}=s_{\ge i}$, the event that $r$ is occupied before 
round $i$ is independent of the event that $(v_i,r)$
is the candidate edge.

Indeed, under this conditioning, whether $r$ is occupied before round $i$
is determined by the face coins of the earlier vertices and the
algorithm's coin tosses in rounds $1,\ldots,i-1$. On the other hand,
since we compute $M_i$ on the entire graph, the candidate edge in
round $i$ depends only on the weight vectors used to compute $M_i$.
Of these vectors, $W_i$ and
$S_{i+1},\ldots,S_n$ are fixed by the conditioning. For each earlier vertex,
the algorithm tosses a fresh independent coin in round $i$ to choose
uniformly between its two faces, regardless of which face was assigned
as the sample. The claimed independence follows.

Thus, removing the conditioning on $e_i=(v_i,r)$
from~\eqref{eq:occupancy-definition}, we obtain
\begin{equation}\label{eq:occupancy-given-samples}
  P_r=\Pr[r\text{ is occupied before round }i\mid S_{\ge i}=s_{\ge i}].
\end{equation}

\emph{Acceptance probabilities in earlier rounds.}
Consider any neighbor $v_j$ of $r$ with $j<i$.
To apply the induction hypothesis in round $j$, fix a possible value
$s_{\ge j}$ of $S_{\ge j}$ that extends the fixed samples $s_{\ge i}$.
Suppose $(v_j,r)$ can be the candidate given $S_{\ge j}=s_{\ge j}$.
Given these samples and this candidate, let $q_j$ be the probability
that $r$ is occupied before round $j$. By the induction hypothesis, $q_j\le 1/2$.
Thus, when $r$ is free, the algorithm accepts $(v_j,r)$ with probability
$\frac{1}{2(1-q_j)}\le 1$. Since $r$ is free with probability $1-q_j$
under this conditioning,
\[
 \Pr[(v_j,r)\text{ is accepted}\mid S_{\ge j}=s_{\ge j},\,e_j=(v_j,r)]
   =(1-q_j)\cdot\frac{1}{2(1-q_j)}=\frac{1}{2}.
\]
To obtain the acceptance probability given the samples alone, we write
\begin{align*}
 \Pr[(v_j,r)\text{ is accepted}\mid S_{\ge j}=s_{\ge j}]
   &=\Pr[(v_j,r)\text{ is accepted},\,e_j=(v_j,r)\mid S_{\ge j}=s_{\ge j}]\\
   &=\Pr[e_j=(v_j,r)\mid S_{\ge j}=s_{\ge j}]\\
   &\qquad{}\cdot\Pr[(v_j,r)\text{ is accepted}\mid S_{\ge j}=s_{\ge j},\,e_j=(v_j,r)]\\
   &=\frac{1}{2}\Pr[e_j=(v_j,r)\mid S_{\ge j}=s_{\ge j}].
\end{align*}
The first equality holds because the algorithm accepts only candidate
edges, and the last uses the acceptance probability $1/2$ computed
above. If $(v_j,r)$ cannot be the
candidate given these samples, its candidacy and acceptance probabilities
are both zero, so the resulting identity still holds.
Taking the expectation over $S_j,\ldots,S_{i-1}$ conditioned on
$S_{\ge i}=s_{\ge i}$ gives
\[
  \Pr[(v_j,r)\text{ is accepted}\mid S_{\ge i}=s_{\ge i}]
    =\frac{1}{2}\Pr[e_j=(v_j,r)\mid S_{\ge i}=s_{\ge i}].
\]

The algorithm occupies $r$ before round $i$ exactly when it accepts
one of the edges $(v_j,r)$ with $j<i$. Since it can accept at most
one such edge, summing the preceding equality over all earlier
neighbors of $r$ and using~\eqref{eq:occupancy-given-samples} gives
\begin{equation}\label{eq:occupancy-sum}
  P_r=\frac{1}{2}\sum_{j<i}
    \Pr[(v_j,r)\in M_j\mid S_{\ge i}=s_{\ge i}],
\end{equation}
where we used the fact that $(v_j,r)$ is the candidate in round $j$
exactly when it belongs to $M_j$. It remains to show that the sum
in~\eqref{eq:occupancy-sum} is at most $1$.

\emph{The auxiliary matching.}
We now show that we can compute all the probabilities
in~\eqref{eq:occupancy-sum} using a single auxiliary matching
$M^{\mathrm{aux}}$, even though the algorithm computes a possibly
different matching in each round. The key observation is that,
conditioned on $S_{\ge i}=s_{\ge i}$, the matchings
$M_1,\ldots,M_{i-1}$ all have the same distribution.

To draw $M^{\mathrm{aux}}$ from this common distribution, we compute
a maximum-weight matching in the same way that the algorithm computes
$M_i$, except that at $v_i$ we use the sample face $s_i$ in place of
the online face $W_i$. Concretely, we use the fixed
samples $s_{\ge i}$ for $v_i,\ldots,v_n$, and for each earlier vertex,
we choose one of its two faces by an independent fair coin toss.

To see why $M_j$ has the same distribution as $M^{\mathrm{aux}}$,
consider the faces used in round $j$.
For each $k<j$,
the algorithm chooses between $S_k$ and $W_k$ by a fresh fair coin.
It uses $W_j$ at $v_j$ and $S_k$ for every $k>j$. By the model's
independent fair coins, $W_j$ and the samples $S_{j+1},\ldots,S_{i-1}$
are also uniform over their respective pairs of faces. Thus,
conditioned on $S_{\ge i}=s_{\ge i}$, the faces before $i$ are
independent and uniform, and the faces from $i$ onward are the fixed
samples $s_{\ge i}$. This is exactly how we choose the weights for
$M^{\mathrm{aux}}$.
Hence, for every earlier neighbor $v_j$ of $r$,
\begin{equation}\label{eq:pointwise-candidate}
  \Pr[(v_j,r)\in M_j\mid S_{\ge i}=s_{\ge i}]=\Pr[(v_j,r)\in M^{\mathrm{aux}}].
\end{equation}

Substituting~\eqref{eq:pointwise-candidate} into~\eqref{eq:occupancy-sum}
and using the fact that $M^{\mathrm{aux}}$ matches $r$ at most once,
we obtain
\begin{equation}\label{eq:occupied}
  P_r=\frac{1}{2}\sum_{j<i}\Pr[(v_j,r)\in M^{\mathrm{aux}}]
     =\frac{1}{2}\Pr[M^{\mathrm{aux}}\text{ matches }r\text{ to some }v_j
                     \text{ with }j<i]\le\frac{1}{2}.
\end{equation}
This completes the induction.
\end{proof}

\paragraph{Implementing the acceptance coin.}
We now show how to generate an acceptance coin with heads probability
$\frac{1}{2}\cdot\frac{1}{1-P_r}$ using at most one additional
maximum-weight matching computation in expectation. The procedure is a
special case of the Bernoulli race of Dughmi, Hartline, Kleinberg, and
Niazadeh~\cite{dughmi2017bernoulli}, as we explain in
Remark~\ref{rem:bernoulli-race}.

\begin{proof}[Proof of Proposition~\ref{prop:implementation}]
By round $i$, the algorithm knows both faces of each earlier vertex
and the samples $s_{\ge i}$, so it can draw $M^{\mathrm{aux}}$.
Each time we draw $M^{\mathrm{aux}}$, we keep $s_{\ge i}$ fixed
and, for each $j<i$, choose between $S_j$ and $W_j$ using a fresh
independent fair coin.

\noindent\begin{minipage}{\linewidth}
Given a candidate edge $(v_i,r)$ with $r$ free, we run the procedure
described in Algorithm~\ref{alg:acceptance-coin}.
\begin{algorithm}[H]
\caption{Generating the acceptance coin}\label{alg:acceptance-coin}
\SetKwBlock{OnTails}{on tails,}{end}
Flip a fresh fair coin\nllabel{line:acceptance-trial}\;
\KwSty{on heads,} \Return{accept}\nllabel{line:coin-accept}\;
\OnTails(draw a fresh independent auxiliary matching $M^{\mathrm{aux}}$\nllabel{line:coin-draw}){
  \lIf{$M^{\mathrm{aux}}$ matches $r$ to some $v_j$ with $j<i$}{start a new trial (go back to step~\ref{line:acceptance-trial})\nllabel{line:coin-restart}}
  \Return{reject}\;
}
\end{algorithm}
\end{minipage}

We claim that the procedure accepts with the stated probability.
By line~\ref{line:coin-restart} of Algorithm~\ref{alg:acceptance-coin}
and~\eqref{eq:occupied}, the probability of starting a new trial is
$\frac{1}{2}\Pr[M^{\mathrm{aux}}\text{ matches }r\text{ to some }v_j
\text{ with }j<i]=P_r$. Thus, the procedure reaches trial $k+1$
with probability $P_r^k$. In each trial it reaches, the procedure
accepts the candidate edge with probability $1/2$ (line~\ref{line:coin-accept}).
Therefore, the acceptance probability is
$\sum_{k\ge0} P_r^k\cdot\frac{1}{2}=\frac{1}{2}\cdot\frac{1}{1-P_r}$.

Each time the coin comes up tails, we compute one auxiliary matching
(line~\ref{line:coin-draw}). The expected number of tails before the
first heads is $1$, and the procedure may stop earlier if we reject
the candidate edge. Thus, we compute at most one auxiliary matching
in expectation.
\end{proof}

\begin{remark}\label{rem:bernoulli-race}
The procedure is the two-coin case of the Bernoulli race
in~\cite[Algorithm~1]{dughmi2017bernoulli}. In each trial, we choose
a coin uniformly at random and flip it. On heads, we return its label.
On tails, we start a fresh trial.

In our procedure, the fresh fair coin selects coin $1$ (accept) on
heads and coin $0$ (reject) on tails. Coin $1$ always comes up heads.
We simulate coin $0$ by drawing $M^{\mathrm{aux}}$. This coin comes up
heads exactly when $M^{\mathrm{aux}}$ contains no edge $(v_j,r)$ with $j<i$,
an event of probability $1-2P_r$ by~\eqref{eq:occupied}. The authors
of~\cite{dughmi2017bernoulli} show that each coin wins the race with
probability proportional to its heads probability. Thus the race returns
$1$ (accept) with probability
$\frac{1}{1+(1-2P_r)}=\frac{1}{2}\cdot\frac{1}{1-P_r}$.
\end{remark}

\section{Vertex arrivals in general graphs}\label{sec:general-arrivals}

In the vertex-arrival model on general graphs~\cite{ezra2022general},
the vertices of an undirected graph $G=(V,E)$ arrive online, one at a
time. When a vertex arrives, its edges to earlier vertices are
revealed along with their online weights. The algorithm must immediately decide whether to match the arriving vertex
to a free earlier neighbor or leave it unmatched. Each match is
irrevocable. A vertex left unmatched on arrival can still be matched
to a later neighbor.

As in Section~\ref{sec:model}, we consider the two-faced model with a
realization-oblivious adversary. The adversary fixes $G$ and the arrival order
$v_1,\ldots,v_n$. For each $v_i$, it fixes two weight vectors $a_i,b_i$
for the edges between $v_i$ and earlier vertices $v_1,\ldots,v_{i-1}$.
For each $j<i$, the entries $a_i(v_j)$ and $b_i(v_j)$ give the two
possible weights of $(v_i,v_j)$ if this edge exists, and both are zero
otherwise. Independently for each $v_i$, a fair coin chooses one of its
two faces as the sample vector $S_i$ and the other as the online vector
$W_i$. Before the first arrival, the algorithm receives $G$ and a sample weight for each
edge. In round $i$, it receives $v_i$ and $W_i$.

We use the same matching algorithm as in the one-sided setting
(Algorithm~\ref{alg:fixed}). Concretely, when
$v_i$ arrives, the algorithm computes the maximum-weight matching $M_i$
on the entire graph. For each earlier vertex $v_j$, it chooses between
$S_j$ and $W_j$ using a fresh independent fair coin. It uses $W_i$
for $v_i$ and the sample weights for all edges whose later endpoint
has yet to arrive.

If $M_i$ matches $v_i$ to an earlier neighbor $r$, then $e_i=(v_i,r)$
is the candidate edge. If $M_i$ leaves $v_i$ unmatched or matches it
to a vertex that has yet to arrive, there is no candidate and the round
ends. Since $v_i$ is free on arrival, the algorithm applies the same
acceptance rule to $r$ as in Algorithm~\ref{alg:fixed}.

\begin{theorem}[Probability competitiveness]\label{thm:general-vertex}
Algorithm~\ref{alg:fixed} is $1/2$-probability-competitive in the
two-faced model on general graphs with a realization-oblivious adversary.
\end{theorem}

\begin{proof}
Fix an instance, an edge $e=(v_i,r)$ with $r\in\{v_1,\ldots,v_{i-1}\}$,
and a possible weight $w$ of $e$.
We show that the three lemmas used to prove Theorem~\ref{thm:one-sided}
also hold for general graphs. We first verify the \emph{candidate edge probability}
of Lemma~\ref{lem:candidate}. We then derive the \emph{acceptance probability}
of Lemma~\ref{lem:acceptance} under the same \emph{occupancy bound} as in
Lemma~\ref{lem:invariant}. Finally, we prove the occupancy bound by
induction on the online round.

\emph{Candidate edge probability.}
The round-$i$ matching $M_i$ uses the online weight of $e$.
The candidate edge $e_i$ equals $e$ exactly
when $e\in M_i$. Since $M_i$ uses an independent uniform face at every
vertex, the proof of Lemma~\ref{lem:candidate} gives
$\Pr[e_i=e,\,W_e=w]=P_{e,w}$.

\emph{Acceptance probability.}
Suppose $e$ can be the candidate at weight $w$.
The arriving vertex $v_i$ is free, and its sample $s_i$
fixes $W_e$. Thus, provided $P_r\le 1/2$, the calculation in
Lemma~\ref{lem:acceptance} gives $\Pr[e\in M\mid e_i=e,\,W_e=w]=1/2$.
Multiplying the candidate edge probability $P_{e,w}$ by this conditional
acceptance probability gives $\Pr[e\in M,\,W_e=w]=P_{e,w}/2$, as in
the proof of Theorem~\ref{thm:one-sided}.

\emph{Occupancy bound.}
It remains to prove $P_r\le 1/2$. We use the same induction as in
Lemma~\ref{lem:invariant}. For the base case, round~$1$ has no
candidate as no earlier vertex has arrived. Assume the bound
holds in every round before $i$, and fix a suffix $s_{\ge i}$ for which
$e_i=(v_i,r)$ is possible. As in~\eqref{eq:occupancy-given-samples},
given this suffix $s_{\ge i}$, the event that $r$ is occupied before
round $i$ is independent of the event that $(v_i,r)$ is the candidate.
Indeed, the suffix fixes the weights used by $M_i$
from $i$ onward, and the fresh coins select independent uniform faces
at earlier vertices regardless of the previous decisions.

We construct the auxiliary matching $M^{\mathrm{aux}}$ as in the proof
of Lemma~\ref{lem:invariant}, using the fixed samples $s_{\ge i}$ and
an independent uniform face at each earlier vertex. Write $r=v_k$ and
consider any neighbor $v_j$ of $r$ with $j<i$.
The edge $(r,v_j)$ can be the candidate only in round $t=\max\{j,k\}<i$,
when its later endpoint arrives.
If $j<k$, then $r$ arrives in round $t$ and $v_j$ must be free for
acceptance. If $k<j$, then $v_j$ arrives in round $t$ and $r$ must be free for acceptance.
In either case, the induction hypothesis gives the occupancy bound for
the earlier endpoint in round $t$. Thus, given $S_{\ge t}$, the algorithm
accepts $(r,v_j)$ with probability $1/2$ if it is the candidate and with
probability $0$ otherwise. Taking the expectation over $S_t,\ldots,S_{i-1}$
conditioned on $S_{\ge i}=s_{\ge i}$ gives
$\Pr[(r,v_j)\text{ is accepted}\mid S_{\ge i}=s_{\ge i}]
=\frac{1}{2}\Pr[e_t=(r,v_j)\mid S_{\ge i}=s_{\ge i}]$.

The edge $(r,v_j)$ is the candidate in round $t$ exactly when $M_t$
contains it. Given $S_{\ge i}=s_{\ge i}$, both $M_t$ and
$M^{\mathrm{aux}}$ use the fixed samples from $i$ onward and independent
uniform faces before $i$. Thus
$\Pr[e_t=(r,v_j)\mid S_{\ge i}=s_{\ge i}]
=\Pr[(r,v_j)\in M^{\mathrm{aux}}]$.
Combining the last two equations gives
\begin{equation}\label{eq:general-earlier-edge}
  \Pr[(r,v_j)\text{ is accepted}\mid S_{\ge i}=s_{\ge i}]
    =\frac{1}{2}\Pr[(r,v_j)\in M^{\mathrm{aux}}].
\end{equation}

These edges account for every way $r$ could have been matched before
round $i$. Their acceptance events are disjoint, and the same auxiliary
matching contains at most one of them. Summing~\eqref{eq:general-earlier-edge}
over all neighbors $v_j$ of $r$ with $j<i$ gives
\begin{equation}\label{eq:general-occupancy}
  P_r=\frac{1}{2}\Pr[M^{\mathrm{aux}}\text{ matches }r
       \text{ to some }v_j\text{ with }j<i]\le\frac{1}{2},
\end{equation}
which closes the induction.
\end{proof}

\emph{Acceptance coin implementation.}
We implement the acceptance coin as in Proposition~\ref{prop:implementation}.
On tails, we draw a fresh auxiliary matching and restart exactly when
it matches $r$ to a vertex that arrived before $v_i$, that is, the event
in~\eqref{eq:general-occupancy}.

\section{Online combinatorial allocation with XOS valuations}\label{sec:xos}

We now consider the \emph{online combinatorial allocation problem},
which is a generalization of the one-sided matching problem studied
in Section~\ref{sec:one-sided}. In this problem, we have a complete
bipartite graph with a set $R$ of \emph{items} on the right and
a set $L$ of \emph{buyers} on the left. The items are available
from the start, and the buyers arrive online, one at a time.
In the matching problem, each buyer could receive at most one item.
Here, a buyer may receive a set of items, called a \emph{bundle}.
An \emph{allocation} assigns to each buyer a bundle (possibly empty) 
such that each item is assigned to at most one buyer.

Each buyer has a \emph{valuation} $\varphi:2^R\to\mathbb{R}_{\ge 0}$,
where $\varphi(B)$ is the value of bundle $B$ to that buyer. We assume
that $\varphi(\varnothing)=0$. When a buyer arrives, the algorithm
learns the buyer's valuation and must immediately decide which of the
remaining items to allocate to that buyer. The goal is to maximize
the \emph{welfare} of the allocation, which is the sum of the buyers'
values for the bundles allocated to them.

We show that when the buyers' valuations are \emph{XOS}, as defined
below, a single sample per buyer suffices to obtain at least half the
expected optimal welfare.

A valuation is \emph{additive} if the value of a bundle is the sum
of the values of its items. A valuation $\varphi$ is \emph{XOS} if
it is the maximum of finitely many additive valuations. That is,
there are nonnegative vectors $\mu^{(1)},\ldots,\mu^{(m)}$ indexed by
$R$ such that
\[
  \varphi(B)=\max_{1\le k\le m}\sum_{r\in B}\mu^{(k)}_r
\]
for every $B\subseteq R$.

\begin{remark*}[Matching as a special case]
It is well known that maximum-weight bipartite matching is a
special case of welfare maximization with XOS valuations~\cite{lehmann2001combinatorial}.
To see this, consider the case in which each buyer assigns to every
nonempty bundle the value of its most valuable item. Such valuations
are called \emph{unit-demand} valuations. Every unit-demand valuation
$\varphi$ is XOS. Indeed, for each item $r$, define a vector
$\mu^{(r)}$ whose entry at $r$ is $\varphi(\{r\})$ and whose other
entries are $0$. Thus, for every nonempty bundle $B$, we have
$\max_{r\in R}\sum_{t\in B}\mu^{(r)}_t=\max_{r\in B}\varphi(\{r\})=\varphi(B)$.

Now consider an instance of maximum-weight bipartite matching.
We view the right vertices as items and the left vertices as buyers
with unit-demand valuations. The value of item $r$ to buyer $v$ is
the weight of $(v,r)$, or $0$ if there is no such edge. Every matching
specifies an allocation of the same value in which each buyer receives
at most one item. Conversely, given any allocation, we obtain a matching
of the same value by matching each buyer who receives a bundle of
positive value to a most valuable item in its bundle.
\end{remark*}

\subsection{The two-faced model with a realization-oblivious adversary}\label{sec:xos-model}

As in Section~\ref{sec:one-sided}, a realization-oblivious adversary
fixes $L$, $R$, and the arrival order $v_1,\ldots,v_n$ before the draws. For
each buyer $v_i$, let $S_i$ and $W_i$ denote the sample and online
valuations, respectively. In the two-faced model, the adversary
fixes two XOS valuations $a_i,b_i$ for each buyer. For each $v_i$, an independent fair coin sets $(S_i,W_i)$ to $(a_i,b_i)$ or
$(b_i,a_i)$. In the single-sample prophet model, $S_i$ and $W_i$
are independently drawn from an unknown distribution $D_{v_i}$ over XOS valuations. The pairs of draws are independent across buyers.

Before the first arrival, the algorithm receives $L$, $R$, and the
sample valuation of each buyer, labeled with the buyer's identity.
As before, the algorithm does not know the arrival order in advance.
An item is \emph{free} until it is allocated, at which point it
becomes \emph{occupied}.
In round $i$, the algorithm observes $v_i$ and $W_i$ and must
immediately and irrevocably allocate to $v_i$ a bundle $T_i\subseteq R$
of free items (possibly empty).

The welfare obtained by the algorithm is $\ALG=\sum_i W_i(T_i)$.
For a collection $x$ of valuations, one per buyer, let $\OPT(x)$
denote the maximum welfare of an allocation under $x$.
In particular, $\OPT(W)$ is the welfare of an
optimal offline allocation for the online valuations $W$.

As in Section~\ref{sec:one-sided}, we prove the guarantee
$\E{\ALG}\ge\frac{1}{2}\E{\OPT(W)}$ in the two-faced model.
The proof of Corollary~\ref{cor:oblivious-transfer} applies with
valuations in place of weight vectors, so the same guarantee holds
in the single-sample prophet model.

\subsection{The allocation algorithm}\label{sec:xos-algorithm}

Our algorithm follows the same approach as the matching algorithm
in Section~\ref{sec:one-sided}. When buyer $v_i$ arrives, we first
draw a \emph{candidate bundle} $B_i$ and then use a randomized rule
to decide which of its free items to accept. The accepted items
form the bundle $T_i\subseteq B_i$ that we allocate to $v_i$.

As in the algorithm with sampling access in~\cite{macrury2026efficient},
we use the standard \emph{configuration linear program} (LP) to
draw $B_i$.
In round $i$, their algorithm
uses $W_i$ and a fresh sample from each other buyer's distribution.
We reuse a single sample per buyer across rounds, as in
Section~\ref{sec:fixed}. This preserves the joint distribution of the valuations
used in each round but introduces dependencies between the
candidate bundles of different buyers.

We choose the candidate bundles so that their expected total value
is at least $\E{\OPT(W)}$. It therefore suffices to show that
$\E{W_i(T_i)}\ge\frac{1}{2}\E{W_i(B_i)}$ for each buyer $v_i$.
In matching, we achieved this by accepting a candidate edge with
probability $1/2$ conditioned on the edge and its weight
(Lemma~\ref{lem:acceptance}).
For bundles, we show that buyer $v_i$ receives each item in $B_i$
with probability $1/2$ conditioned on the valuation $W_i$ and the
candidate bundle $B_i$.

To see why this suffices, fix $W_i=\varphi$ and $B_i=B$. Since
$\varphi$ is XOS, we can choose a vector $\mu$ attaining the maximum
in the definition of $\varphi(B)$, so that $\varphi(B)=\sum_{r\in B}\mu_r$.
For every subset $T\subseteq B$, the maximum defining $\varphi(T)$
is taken over the same vectors, so $\varphi(T)\ge\sum_{r\in T}\mu_r$.
Thus, if $T$ is a random subset of $B$ that contains each item of
$B$ with probability $1/2$, then by linearity of expectation,
\begin{equation}\label{eq:xos-subset}
  \E{\varphi(T)}\ge\E{\sum_{r\in T}\mu_r}
    =\sum_{r\in B}\mu_r\Pr[r\in T]=\frac{1}{2}\varphi(B).
\end{equation}
The events $r\in T$ need not be independent.

\paragraph{Choosing the candidate bundle.}
When $v_i$ arrives, we choose a valuation $x_j$ for each buyer $v_j$
just as we chose weight vectors in Algorithm~\ref{alg:fixed}.
For each $j<i$, we choose between $S_j$ and $W_j$ using a fresh
independent fair coin. We set $x_i=W_i$ and $x_j=S_j$ for each
$j>i$.

The direct analogue of the candidate edge in matching would be
the bundle assigned to $v_i$ in an optimal allocation for $x$.
However, computing such an allocation is NP-hard even when each XOS
valuation is given by its list of vectors, as shown by Dobzinski,
Nisan, and Schapira~\cite{dobzinski2010approximation}.

We therefore use the standard configuration LP studied by
Bikhchandani and Mamer~\cite{bikhchandani1997competitive}.
In this relaxation, we assign to each buyer a probability distribution
over bundles. The constraint that each item be assigned to at most
one buyer is relaxed to hold only in expectation, when we draw one
bundle for each buyer from the corresponding distribution. The
objective is to maximize the expected total value of the bundles drawn.

More formally, for each buyer $v_j$ and each bundle $B\subseteq R$,
let $q_{j,B}$ denote the probability of drawing $B$ for $v_j$.
Then $p_{j,r}=\sum_{B:\,r\in B}q_{j,B}$ is the probability that
the bundle drawn for $v_j$ contains item $r$.
The configuration LP for $x$ is
\begin{align}
  \text{maximize}\quad
    & \sum_{j=1}^n\sum_{B\subseteq R} x_j(B)q_{j,B} \notag\\
  \text{subject to}\quad
    & \sum_{B\subseteq R} q_{j,B}=1
      && (1\le j\le n), \notag\\
    & p_{j,r}=\sum_{B:\,r\in B}q_{j,B}
      && (1\le j\le n,\ r\in R), \notag\\
    & \sum_{j=1}^n p_{j,r}\le 1
      && (r\in R), \label{eq:xos-capacity}\\
    & q_{j,B}\ge 0
      && (1\le j\le n,\ B\subseteq R). \notag
\end{align}
We refer to inequality~\eqref{eq:xos-capacity} as the \emph{item constraint} for $r$.

Given any allocation, we obtain a feasible LP solution of the same
value by assigning probability one to each buyer's bundle. Thus the
optimal LP value $\mathrm{LP}(x)$ is at least $\OPT(x)$.

In round $i$, we solve the LP for $x$ on all items, including those
already occupied. As in matching, we treat the optimal solution to
the configuration LP as unique for every $x$ by breaking ties
consistently.\footnote{We assign each buyer and each item a distinct
label that remains fixed throughout. We always present the input to
the same deterministic LP algorithm in the order induced by these
labels, so that we obtain the same optimal solution for the same
assignment of valuations to the buyers.} We denote this solution by
$q(x)$.
We draw a \emph{candidate bundle} only for the arriving buyer $v_i$.
Using fresh randomness, we set $B_i=B$ with probability $q_{i,B}(x)$.
At the end of this section, we explain how to carry out all these
steps efficiently.

\paragraph{The acceptance rule.}
As in matching, let $S_{\ge i}=(S_i,\ldots,S_n)$ denote the samples
of the current and later buyers. Fix a two-faced instance and a
possible realization $S_{\ge i}=s_{\ge i},\,B_i=B$.
For each $r\in B$, define the conditional occupancy probability of $r$ by
\begin{equation}\label{eq:xos-occupancy-definition}
  P_r=\Pr\!\left[r\text{ is occupied before round }i
       \,\middle|\,S_{\ge i}=s_{\ge i},\,B_i=B\right].
\end{equation}
If $r$ is occupied, we skip it. If $r$ is free, we accept it with
probability $\frac{1}{2}\cdot\frac{1}{1-P_r}$, as in
Algorithm~\ref{alg:fixed}.

The following lemma ensures that this is a valid probability.

\begin{lemma}[Occupancy bound]\label{lem:xos-occupancy}
Fix a round $i$ and a possible realization
$S_{\ge i}=s_{\ge i},\,B_i=B$. Then $P_r\le 1/2$ for every $r\in B$.
\end{lemma}

We prove Lemma~\ref{lem:xos-occupancy} after establishing the welfare
guarantee. Its proof will also be useful in establishing the following
proposition.

\begin{proposition}[Implementing the acceptance coins]\label{prop:xos-implementation}
Given a candidate bundle $B_i$, the algorithm can generate an
acceptance coin for each free item $r\in B_i$ with heads probability
$\frac{1}{2}\cdot\frac{1}{1-P_r}$. Generating all these coins
together requires solving at most one additional configuration LP
in expectation.
\end{proposition}

Before proving our welfare guarantee, we briefly explain how we
adapt the analysis in Section~\ref{sec:one-sided} to the algorithm
we have just described. In each round, the valuations $x$ used to
solve the LP have the same distribution as $W$. We use this to
show that the expected
total value of the candidate bundles is $\E{\mathrm{LP}(W)}$.
Assuming $P_r\le 1/2$, we then show that the expected welfare is
at least half this value.

The key step in our analysis is to establish the occupancy bound
$P_r\le 1/2$ (Lemma~\ref{lem:xos-occupancy}). Since we reuse the samples across
rounds, the event that a fixed item $r$ is already occupied need
not be independent of the candidate bundle $B_i$. As in matching,
however, we show that this independence holds once we condition on
$S_{\ge i}$. We can therefore drop the conditioning on $B_i=B$ from
the definition of $P_r$.

To bound $P_r$, we would like to apply the item
constraint~\eqref{eq:xos-capacity} for $r$. However, this constraint
applies to a single LP solution, whereas we solve a separate LP in
each round. We proceed as in the proof of Lemma~\ref{lem:invariant},
using an optimal solution to a single random auxiliary LP in place
of the auxiliary matching $M^{\mathrm{aux}}$. We show that, conditioned on
$S_{\ge i}=s_{\ge i}$, the probability that an earlier buyer $v_j$
receives $r$ is half the probability that a bundle drawn for $v_j$
from this auxiliary solution contains $r$. Since we use the same
auxiliary solution for all earlier buyers, the latter probabilities
sum to at most $1$ by the item constraint. Summing over $j<i$
therefore gives $P_r\le 1/2$.

\begin{theorem}\label{thm:xos}
In the two-faced model with XOS valuations and a realization-oblivious
adversary, the allocation algorithm satisfies
\[
  \E{\ALG}\ge\frac{1}{2}\E{\mathrm{LP}(W)}
           \ge\frac{1}{2}\E{\OPT(W)}.
\]
\end{theorem}
\begin{proof}
Fix a two-faced instance.

\emph{Value of the candidate bundles.}
We show that $\E{W_i(B_i)}$ equals buyer $v_i$'s expected
contribution to $\mathrm{LP}(W)$.

The valuations $x$ used in round $i$ have the same distribution as
$W$ (as in the proof of Lemma~\ref{lem:candidate}). Indeed, for each
$j<i$, we choose between $S_j$ and $W_j$ using a fresh fair coin.
The model's fair coins determine $W_i$ and the samples of the later
buyers. Thus, we use a uniformly chosen face of each buyer,
independently across buyers.

Conditioned on $x$, the expected value of $B_i$ to $v_i$ is
precisely $v_i$'s contribution to $\mathrm{LP}(x)$, since $x_i=W_i$
and we draw each bundle $B$ with probability $q_{i,B}(x)$. Thus,
\[
  \E{W_i(B_i)}
    =\E{\sum_B x_i(B)q_{i,B}(x)}
    =\E{\sum_B W_i(B)q_{i,B}(W)}.
\]
The last equality follows since $x$ and $W$ have the same distribution.
Summing over $i$ gives $\sum_i\E{W_i(B_i)}=\E{\mathrm{LP}(W)}$.

\emph{Acceptance probability and welfare.}
Fix a possible realization $S_{\ge i}=s_{\ge i},\,B_i=B$ and an item
$r\in B$. Under this conditioning, $r$ is free with probability $1-P_r$.
When $r$ is free, we accept it with probability
$\frac{1}{2}\cdot\frac{1}{1-P_r}$, which is at most $1$ by the
occupancy bound $P_r\le 1/2$ (Lemma~\ref{lem:xos-occupancy}).
Thus, as in the proof of
Lemma~\ref{lem:acceptance},
\begin{equation}\label{eq:xos-half}
  \Pr[r\in T_i\mid S_{\ge i}=s_{\ge i},\,B_i=B]
    =(1-P_r)\cdot\frac{1}{2}\cdot\frac{1}{1-P_r}=\frac{1}{2}.
\end{equation}

Now fix a possible realization $W_i=\varphi,\,B_i=B$.
On a fixed two-faced instance, $S_i$ and $W_i$ determine each other.
Thus, taking the expectation in~\eqref{eq:xos-half} over the later
samples $S_{i+1},\ldots,S_n$ conditioned on $W_i=\varphi$ and $B_i=B$
gives
$\Pr[r\in T_i\mid W_i=\varphi,\,B_i=B]=1/2$ for every $r\in B$.
Applying~\eqref{eq:xos-subset} to the random subset $T_i$ of $B$
under this conditioning, we obtain
$\E{W_i(T_i)\mid W_i=\varphi,\,B_i=B}\ge\frac{1}{2}\varphi(B)$.
Taking the expectation over $W_i$ and $B_i$ gives
$\E{W_i(T_i)}\ge\frac{1}{2}\E{W_i(B_i)}$.
Summing over buyers, we obtain
\[
  \E{\ALG}\ge\frac{1}{2}\sum_i\E{W_i(B_i)}
           =\frac{1}{2}\E{\mathrm{LP}(W)}
           \ge\frac{1}{2}\E{\OPT(W)}. \qedhere
\]
\end{proof}

\begin{proof}[Proof of Lemma~\ref{lem:xos-occupancy} (Occupancy bound)]
Fix a two-faced instance.
We prove $P_r\le 1/2$ by induction on the round $i$, as in the proof
of Lemma~\ref{lem:invariant}. Before the first arrival every item
is free, so $P_r=0$ and we accept each item in $B_1$ with
probability $1/2$. Now fix $i>1$ and assume the bound holds in every
earlier round. Fix a possible realization $S_{\ge i}=s_{\ge i},\,B_i=B$
and an item $r\in B$.

We first remove the conditioning on $B_i=B$ from the definition of
$P_r$ in~\eqref{eq:xos-occupancy-definition}. Recall that the algorithm
chooses the valuations used in round $i$ just as
Algorithm~\ref{alg:fixed} chooses the weight vectors. Thus, as in
the proof of Lemma~\ref{lem:invariant}, conditioned on
$S_{\ge i}=s_{\ge i}$, the allocation decisions made in earlier rounds
are independent of these valuations.
Since the algorithm solves the LP on all items, the distribution
from which it draws $B_i$ depends only on these valuations.
Moreover, it draws $B_i$ using fresh randomness. Hence, under the
same conditioning, the event that $r$ is occupied before round $i$
is independent of $B_i$, and we obtain $P_r=\Pr[r\text{ is occupied before round }i\mid S_{\ge i}=s_{\ge i}]$.

Consider any earlier buyer $v_j$ ($j<i$).
By the induction hypothesis, the acceptance rule is valid in round
$j$, so the same calculation as in~\eqref{eq:xos-half} applies. Conditioned
on $S_{\ge j}$ and $B_j$, buyer $v_j$ receives $r$ with probability
$1/2$ if $r\in B_j$ and $0$ otherwise. Taking the expectation over
$S_j,\ldots,S_{i-1}$ and $B_j$ conditioned on $S_{\ge i}=s_{\ge i}$
gives
$\Pr[r\in T_j\mid S_{\ge i}=s_{\ge i}]
=\frac{1}{2}\Pr[r\in B_j\mid S_{\ge i}=s_{\ge i}]$.

Item $r$ is occupied before round $i$ exactly when one of the earlier
buyers receives it. Since we can allocate $r$ at most once, summing
the preceding equality over all earlier buyers gives
\begin{equation}\label{eq:xos-earlier}
  P_r=\frac{1}{2}\sum_{j<i}\Pr[r\in B_j\mid S_{\ge i}=s_{\ge i}].
\end{equation}
It remains to show that the sum in~\eqref{eq:xos-earlier} is at most $1$.

To apply the item constraint~\eqref{eq:xos-capacity} for $r$, we show
that we can compute all the probabilities in~\eqref{eq:xos-earlier}
using a single auxiliary LP.
As in the construction of $M^{\mathrm{aux}}$, we use the fixed
samples $s_{\ge i}$ for $v_i,\ldots,v_n$ and choose one of the two
faces of each earlier buyer uniformly and independently.
In particular, we use $s_i$ for $v_i$ because this is the valuation
we used for $v_i$ in every earlier round.
Fix the resulting optimal solution to the auxiliary LP. For each
$j<i$, let $p^{\mathrm{aux}}_{j,r}$ be the probability that a bundle
drawn for $v_j$ from this solution contains $r$.
Note that this probability is taken only over the draw of the bundle.

Fix $j<i$. Conditioned on $S_{\ge i}=s_{\ge i}$, the valuations
used in round $j$ have the same joint distribution as those in
the auxiliary LP. Indeed, as in the proof of~\eqref{eq:pointwise-candidate},
the algorithm's fresh coins choose the faces of $v_1,\ldots,v_{j-1}$,
and the model's coins determine $W_j,S_{j+1},\ldots,S_{i-1}$.
These choices are independent and uniform, and for $v_i,\ldots,v_n$
we use the fixed samples $s_{\ge i}$.

Thus, the two LP solutions also have the same distribution. We draw
$B_j$ from the distribution for $v_j$ in the round-$j$ solution, so
$\Pr[r\in B_j\mid S_{\ge i}=s_{\ge i}]=\E{p^{\mathrm{aux}}_{j,r}}$,
where the expectation is over the faces chosen for the auxiliary LP.

Substituting this equality into~\eqref{eq:xos-earlier} and using
linearity of expectation, we obtain
\begin{equation}\label{eq:xos-occupied}
  P_r=\frac{1}{2}\E{\sum_{j<i}p^{\mathrm{aux}}_{j,r}}\le\frac{1}{2},
\end{equation}
where the inequality follows from the item constraint~\eqref{eq:xos-capacity},
since all the probabilities $p^{\mathrm{aux}}_{j,r}$ come from the
same LP solution. This completes the induction.
\end{proof}

\paragraph{Implementing the acceptance coins.}
In Proposition~\ref{prop:implementation}, we generated one acceptance
coin for the candidate edge. Here we need one coin for each free
item in $B_i$. Generating these coins separately could require
solving an auxiliary LP for each such item. However, as we observed
in~\eqref{eq:xos-subset}, the acceptance decisions need not be
independent. We can therefore use the same fair coin toss and the
same auxiliary LP for all these items in each trial.

\begin{proof}[Proof of Proposition~\ref{prop:xos-implementation}]
As in the matching case, we can construct the auxiliary LP using
only the information available in round $i$.

Given a candidate bundle $B_i$, we run the procedure described in
Algorithm~\ref{alg:xos-acceptance-coins} to determine the bundle
$T_i$ allocated to $v_i$.

\medskip
\begin{algorithm}[H]
\caption{Generating the acceptance coins}\label{alg:xos-acceptance-coins}
\SetKwBlock{OnBundleTails}{on tails,}{end}
Let $U$ be the set of free items in $B_i$\;
\While{$U\neq\varnothing$}{
  Flip a fresh fair coin\nllabel{line:xos-trial-coin}\;
  \KwSty{on heads,} \Return{$U$}\nllabel{line:xos-accept}\;
  \OnBundleTails(solve a fresh auxiliary LP\nllabel{line:xos-aux-lp}){
    \ForEach{$r\in U$}{
      Keep $r$ in $U$ with probability $\sum_{j<i}p^{\mathrm{aux}}_{j,r}$
      and remove it otherwise\nllabel{line:xos-keep}\;
    }
  }
}
\Return{$\varnothing$}\;
\end{algorithm}
\medskip

As in Algorithm~\ref{alg:acceptance-coin}, we keep $s_{\ge i}$
fixed throughout the procedure. Each time we solve the auxiliary LP
in line~\ref{line:xos-aux-lp}, we choose between $S_j$ and $W_j$
using a fresh independent fair coin for each $j<i$. We solve the LP
on all items, regardless of which items remain in $U$.

Recall that $p^{\mathrm{aux}}_{j,r}$ is the probability that a
bundle drawn for $v_j$ from this solution contains $r$. By the item
constraint~\eqref{eq:xos-capacity}, the sum of these probabilities
over all earlier buyers is at most $1$. In line~\ref{line:xos-keep},
we use this sum as the probability of keeping $r$ in $U$, tossing
a fresh coin for each item.

Fix $S_{\ge i}=s_{\ge i}$ and $B_i=B$, and consider a free item
$r\in B$. As in the proof of Proposition~\ref{prop:implementation},
we first compute the probability of starting a new trial for $r$.
In any trial that starts with $r\in U$, this happens precisely when
the coin in line~\ref{line:xos-trial-coin} comes up tails and we keep
$r$ in $U$ (line~\ref{line:xos-keep}). Conditioned on tails, the
solution to the auxiliary LP has the same distribution as in the
proof of Lemma~\ref{lem:xos-occupancy}, regardless of which other
items remain in $U$. Indeed, we use fresh randomness in each trial
and solve the LP on all items. Thus, by~\eqref{eq:xos-occupied},
the probability that $r$ reaches the next trial is
$\frac{1}{2}\E{\sum_{j<i}p^{\mathrm{aux}}_{j,r}}=P_r$,
where the expectation is over the choices of faces for the earlier
buyers.

It follows that $r$ reaches trial $k+1$ with probability $P_r^k$.
In each trial it reaches, we accept $r$ with probability $1/2$
(line~\ref{line:xos-accept}). Therefore, the probability of accepting
$r$ is
$\sum_{k\ge 0}P_r^k\cdot\frac{1}{2}
=\frac{1}{2}\cdot\frac{1}{1-P_r}$, as required.

Each time the shared fair coin comes up tails, we solve one
auxiliary LP, regardless of how many items remain in $U$. The
expected number of tails before the first heads is $1$, and the
procedure may stop earlier if $U$ becomes empty. Thus, we solve
at most one additional LP in expectation.
\end{proof}

\paragraph{Running time.}
Although the configuration LP has exponentially many variables,
Blumrosen and Nisan~\cite[Theorem~11.24]{blumrosen2007combinatorial}
show how to compute an optimal solution in polynomial time.
The solution they compute has only polynomially many nonzero
entries, which they list explicitly.\footnote{In their formulation,
the probabilities for each buyer may sum to less than $1$. We
assign any remaining probability to the empty bundle.}
They do so by applying the ellipsoid method to the dual LP,
using a separation oracle that requires access to the following
type of query. Given a price $\pi_r$ for each item $r\in R$, a
\emph{demand query} to a buyer with valuation $\varphi$ returns
a bundle $B$ maximizing
its value minus its total price, that is,
$\varphi(B)-\sum_{r\in B}\pi_r$.

We assume that the algorithm can make demand queries to each
valuation it observes.\footnote{We assume that the demand oracle
returns the same bundle whenever queried with the same valuation
and prices.}
This assumption is satisfied, for example, when XOS valuations
are given explicitly as lists of vectors, in which case
demand queries can be answered in polynomial time in the size of
the representation~\cite{dobzinski2010approximation}.

Since the list of nonzero entries has polynomial size, we can
efficiently draw the candidate bundle $B_i$ from the distribution
corresponding to $v_i$. Similarly, given the solution to the
auxiliary LP, we can compute the probability
$\sum_{j<i}p^{\mathrm{aux}}_{j,r}$ in line~\ref{line:xos-keep}
of Algorithm~\ref{alg:xos-acceptance-coins} by summing the entries
corresponding to earlier buyers and bundles containing $r$.

We solve one LP to draw $B_i$ and, by
Proposition~\ref{prop:xos-implementation}, at most one additional LP
in expectation to generate all the acceptance coins for buyer $v_i$.
Thus, the algorithm runs in expected polynomial time given demand
oracle access to the valuations.

\bibliographystyle{alpha}
\bibliography{citations}

\clearpage
\appendix
\section{A gap in the proof of the \texorpdfstring{$2/5$}{2/5} upper bound}\label{sec:adverse}\label{subsec:knr-gap}

In our earlier work with Raz~\cite[Theorem~4.2]{kaplan2022online},
we considered bipartite matching with one-sided vertex arrivals in
the two-faced model. We claimed that no algorithm could achieve a
competitive ratio greater than $2/5$ against a \emph{realization-aware
adversary}, who may choose the arrival order after seeing all the
sample and online weights.

Our $1/2$ guarantee against a realization-oblivious adversary does not
contradict this claim. However, in every instance used in the proof, the arrival
order is fixed before the face coins are tossed. By
Corollary~\ref{cor:one-sided-weight}, Algorithm~\ref{alg:fixed} is
therefore $1/2$-competitive on all these instances.

The gap in the proof concerns the probability that a right vertex
remains free until the last arrival. For the three main instances
used in the proof (described below), we showed that a $c$-competitive
algorithm must leave each fixed right vertex free with probability
at least $c$. This probability is taken over the face coins that
determine the sample and online weights and the algorithm's private
coins. The proof then uses the same bound after conditioning on a
particular realization of the sample. But once the sample is fixed,
the bound may no longer hold. We show that for Algorithm~\ref{alg:fixed}
this conditioning can reduce the probability from $1/2$ to $0$.

\emph{The three instances.}
Consider the three instances from~\cite{kaplan2022online}.
The left vertices $x_1,x_2,z$ arrive in this order and each
has neighbors $r_1,r_2$.
Throughout this section, $S_y$ and $W_y$ denote the sample and
online vectors of a left vertex $y$, with coordinates in the
order $r_1,r_2$. In the two-faced model, $a_y,b_y$ denote its
two faces.

In all three instances $a_{x_1}=b_{x_1}=(1,1)$ and
$a_z=b_z=(0,0)$. The instances differ only in the two faces
of $x_2$. Each face gives positive weight to a single edge.
We set this weight to $2$, the value used in~\cite{kaplan2022online}
to obtain $2/5$. Up to exchanging the faces, there are three
possibilities. In $I_1$ both faces of $x_2$ are $(2,0)$, and
in $I_2$ both are $(0,2)$. In $I_{1,2}$ one face is $(2,0)$
and the other is $(0,2)$.

On every realization, the optimum takes the edge of weight $2$
at $x_2$ and matches $x_1$ to the other endpoint. Thus $\E{\OPT(W)}=3$,
so a $c$-competitive algorithm must earn at least $3c$ in
expectation from the first two arrivals.

\emph{The occupancy bound.}
Although both faces of $z$ are $(0,0)$, it is shown
in~\cite{kaplan2022online} that a $c$-competitive algorithm
must leave each right vertex free with probability at least
$c$ until $z$ arrives. Indeed, the algorithm could see the same
sample $S$ on an instance where an arbitrarily heavy edge
arrives last.

Fix one of the three instances $I$ and a right vertex $r$.
Let $F_r$ be the event that $r$ is free just before $z$ arrives,
and write $\Pr_I$ for probability on $I$ over the face coins
and the algorithm's private coins. We omit the subscript when
the instance is clear. Form a new instance $I'$ by giving
$(z,r)$ an arbitrarily large weight $w$ on one face of $z$.
With probability $1/2$ this face arrives online. When it does,
$S_z=(0,0)$, just as in $I$. The face assignments at $x_1,x_2$
are independent of this event, so the entire sample and the first
two arrivals have the same distribution as on $I$. Hence $r$ is
free with probability $\Pr_I[F_r]$ when the heavy edge arrives.

On $I'$, the optimum earns at least $w/2$ in expectation. The
algorithm earns at most $3$ before $z$ and can take the heavy
edge only if $r$ is free. Hence on $I'$,
\[
  c\,\frac{w}{2}\le c\,\E{\OPT(W)}\le \E{\ALG}
  \le 3+\frac{w}{2}\Pr_I[F_r].
\]
Since $\Pr_I[F_r]$ does not depend on $w$, letting $w$ grow
gives $\Pr_I[F_r]\ge c$.

Thus on each of $I_1,I_2,I_{1,2}$, the algorithm can occupy any
fixed right vertex before $z$ with probability at most $1-c$.

\emph{The decision at $x_1$.}
When $x_1$ arrives, the algorithm can match it to $r_1$ or
$r_2$ for weight $1$, or leave it unmatched. To compare the
three instances, we record what the algorithm has seen at
the time of this decision.

In any online round, the algorithm's \emph{view} $h$ of
the input consists of the entire sample $S$ and the sequence
of pairs $(y,W_y)$ in order of arrival, up to and including
the current vertex. At $x_1$ the algorithm has seen $S$ and
$W_{x_1}=(1,1)$. Only $S_{x_2}$ varies.

The two tables below show the possible views at $x_1$.
We write $h_i$ for the view in which the sample assigns
weight $2$ to $(x_2,r_i)$. In these and all subsequent tables
of views, each column corresponds to a left vertex $y$.
Row $S$ gives its sample vector $S_y$. Row $W$ gives its online
vector $W_y$ if $y$ has arrived and a question mark otherwise.
We box the online vector of the vertex the algorithm must
now match or leave unmatched. We specify the arrival order
separately in the text.
\[
 h_1 =
 \begin{array}{c|ccc}
    & x_1 & x_2 & z \\ \hline
  S & (1,1) & (2,0) & (0,0) \\
  W & \boxed{(1,1)} & ? & ?
 \end{array}
 \qquad
 h_2 =
 \begin{array}{c|ccc}
    & x_1 & x_2 & z \\ \hline
  S & (1,1) & (0,2) & (0,0) \\
  W & \boxed{(1,1)} & ? & ?
 \end{array}
\]
For example, at $h_1$ the algorithm cannot distinguish $I_1$
from $I_{1,2}$. Matching $x_1$ to $r_1$ would block the edge of
weight $2$ on $I_1$, whereas matching it to $r_2$ would block
that edge on $I_{1,2}$.

Write $p_j(h)$ for the probability that the algorithm matches
the current vertex to $r_j$ given that its view is $h$.
This probability is over the algorithm's private coins,
including those used in earlier rounds. If two instances
on the same graph give rise to $h$, then $p_j(h)$ is the
same on both. Indeed, the coins are independent of the
sample, the online weights, and the arrival order. Given
$h$, they determine all the algorithm's decisions up to
and including the current one.

The proof in~\cite{kaplan2022online} aims to rule out $c>2/5$.
To see where the intended contradiction fails, suppose that
the algorithm is $c$-competitive for some $c>2/5$. We first
use $I_1$ and $I_2$ to determine which endpoint the algorithm
is more likely to choose for $x_1$. We then examine the same
decisions on $I_{1,2}$.

On $I_1$ the algorithm always has view $h_1$ at $x_1$. If we count
$2$ units of reward whenever the algorithm occupies $r_1$
before $z$, we overcount by $1$ precisely when it matches
$x_1$ to $r_1$. The only reward at $r_2$ comes from matching
$x_1$ to $r_2$ for weight $1$. Hence
\[
  3c\le \E{\ALG}
  =2\bigl(1-\Pr[F_{r_1}]\bigr)-p_1(h_1)+p_2(h_1)
  \le 2(1-c)-p_1(h_1)+p_2(h_1).
\]
Thus $p_2(h_1)-p_1(h_1)\ge 5c-2$. The same argument on $I_2$
gives $p_1(h_2)-p_2(h_2)\ge 5c-2$.

\emph{The gap in the conditioning argument.}
Now consider $I_{1,2}$. Suppose the algorithm has view $h_2$ at
$x_1$. Since $c>2/5$, the inequality from $I_2$ gives
$p_1(h_2)-p_2(h_2)\ge 5c-2>0$. Thus the algorithm is more
likely to match $x_1$ to $r_1$ than to $r_2$. On $I_2$,
matching $x_1$ to $r_1$ leaves $r_2$ free for the edge of
weight $2$. On $I_{1,2}$, the same decision blocks that edge,
since $S_{x_2}=(0,2)$ implies $W_{x_2}=(2,0)$. At $h_1$ the
inequality from $I_1$ gives the same conclusion with the roles
of $r_1,r_2$ reversed. Thus for either view, conditioned
on matching $x_1$, the algorithm blocks the edge of weight $2$
with probability greater than $1/2$.

To turn this observation into a contradiction, the proof
in~\cite{kaplan2022online} repeats the reward calculation
after fixing the sample. On $I_{1,2}$ it suffices to fix
$S_{x_2}$. Since the algorithm is $c$-competitive on $I_{1,2}$,
we have $\E{\ALG}\ge 3c$. Thus at least one of the two values
of $S_{x_2}$ must give conditional expected reward at least
$3c$. Suppose without loss of generality that this value is
$(0,2)$. The online weights are then exactly those of $I_1$,
but the algorithm has view $h_2$ at $x_1$. Counting the reward
as on $I_1$ gives
\[
  3c\le \E{\ALG\mid S_{x_2}=(0,2)}
  =2\bigl(1-\Pr[F_{r_1}\mid S_{x_2}=(0,2)]\bigr)
   -p_1(h_2)+p_2(h_2).
\]
Since $p_1(h_2)>p_2(h_2)$, we have
$2\bigl(1-\Pr[F_{r_1}\mid S_{x_2}=(0,2)]\bigr)>3c$.
If $\Pr[F_{r_1}\mid S_{x_2}=(0,2)]\ge c$, we would obtain
$2(1-c)>3c$ and hence $c<2/5$, a contradiction.

This is the gap in~\cite{kaplan2022online}. The heavy-edge
argument above gives $\Pr[F_{r_1}]\ge c$, with $S_{x_2}$ still
random. The proof applies this unconditional bound after
conditioning on $S_{x_2}=(0,2)$.

\emph{How Algorithm~\ref{alg:fixed} achieves $1/2$ on $I_{1,2}$.}
Consider again the sample $S_{x_2}=(0,2)$. The algorithm's
round-one matching $M_1$ uses the sampled edge $(x_2,r_2)$
of weight $2$ and therefore matches $x_1$ to $r_1$. Since
$r_1$ is initially free, the algorithm accepts the candidate
edge $(x_1,r_1)$ with probability $1/2$.

In round two, the algorithm uses $W_{x_2}=(2,0)$ for $x_2$
and $(1,1)$ for $x_1$, whichever face of $x_1$ it chooses.
It computes $M_2$ on the entire graph, so the candidate edge
is $(x_2,r_1)$ whether or not the algorithm accepted $(x_1,r_1)$.
Thus the occupancy probability $P_{r_1}$ in~\eqref{eq:occupancy-definition}
is the probability of accepting $(x_1,r_1)$ given this sample,
namely $1/2$. If $r_1$ is free, the algorithm accepts $(x_2,r_1)$
with probability $\frac{1}{2}\cdot\frac{1}{1-P_{r_1}}=1$.

The algorithm therefore earns $1$ or $2$ with equal probability.
In either case, just before $z$ arrives, $r_1$ is occupied and
$r_2$ is free. For $S_{x_2}=(2,0)$ the roles of $r_1$ and $r_2$
are reversed. Thus $\E{\ALG}=3/2=\frac{1}{2}\E{\OPT(W)}$.
Since the two samples are equally likely, $\Pr[F_{r_1}]=1/2$
but $\Pr[F_{r_1}\mid S_{x_2}=(0,2)]=0$.

\end{document}